\documentclass[12pt,a4paper]{article}
\usepackage[margin=1in]{geometry}
\usepackage[T1]{fontenc}\usepackage[utf8]{inputenc}\usepackage{mathpazo}\usepackage{microtype}\usepackage{graphicx}\usepackage{setspace}\usepackage{xcolor}
\usepackage[labelfont=bf,labelsep=colon,font=normalsize,skip=8pt]{caption}
\usepackage[numbers,super,sort&compress]{natbib}\usepackage[hyphens]{url}
\definecolor{link}{RGB}{20,50,110}\usepackage[colorlinks,allcolors=link]{hyperref}
\hypersetup{pdftitle={Generative AI in diplomacy: Evidence from the United Nations},pdfauthor={Magnus Lundgren and Julian Walterskirchen}}
\graphicspath{{figures/}}\expandafter\def\expandafter\UrlOrds\expandafter{\UrlOrds\do\:}\emergencystretch=1.5em\clubpenalty=10000\widowpenalty=10000\displaywidowpenalty=10000
\newcommand{\fignotes}[1]{\par\vspace{6pt}\begin{minipage}{\textwidth}\footnotesize\setstretch{1.08}\textit{Notes:} #1\end{minipage}}
\makeatletter\renewcommand{\@biblabel}[1]{#1.}
\renewcommand{\section}{\@startsection{section}{1}{\z@}{-3.2ex plus -1ex minus -.2ex}{1.6ex plus .2ex}{\normalfont\large\bfseries}}
\renewcommand{\paragraph}{\@startsection{paragraph}{4}{\z@}{1.6ex plus .5ex minus .2ex}{-.8em}{\normalfont\normalsize\bfseries}}\makeatother
\newcommand{\titlepageblock}[2]{\begin{titlepage}\hypersetup{linkcolor=black}\renewcommand{\thefootnote}{\fnsymbol{footnote}}\centering
\vspace*{\stretch{2}}
{\LARGE\setstretch{1.15}Generative AI in diplomacy:\\Evidence from the United Nations\footnote{Correspondence: \href{mailto:magnus.lundgren@gu.se}{magnus.lundgren@gu.se}. Comments are welcome.}\par}
\vspace{40pt}
{\setstretch{1.15}\begin{tabular}[t]{c}{\large Magnus Lundgren}\\[4pt]University of Gothenburg\\Tokyo College, University of Tokyo\end{tabular}\hspace{3em}\begin{tabular}[t]{c}{\large Julian Walterskirchen}\\[4pt]University of Gothenburg\end{tabular}\par}
\vspace{34pt}
{December 23, 2026\\[3pt]Working paper\par}
\vspace{50pt}
\begin{minipage}{.86\textwidth}\small\setstretch{1.2}
{\centering\textbf{Abstract}\par}\vspace{8pt}
#1\par\vspace{12pt}
\textbf{Keywords:} #2
\end{minipage}
\vspace*{\stretch{3}}
\end{titlepage}}
\begin{document}
\titlepageblock{We examine the extent to which generative AI is used in diplomatic statements at the United Nations. We score more than 11,000 national statements from 2022 to 2026 with two commercial AI detectors, Pangram and GPTZero, and report three key findings. First, whereas the detectors flag no statements before the release of ChatGPT, in 2026 they identify between 43 and 53 percent of statements as incorporating at least some AI-generated text. Second, prevalence is highest among countries with fewer diplomats and low per-capita income, and lowest among major powers and in jointly negotiated resolutions. Third, AI-flagged statements use longer words, more nominalizations, and shorter sentences than other statements by the same country, but we do not find strong evidence of homogenization of content. Our findings suggest that AI-assisted drafting may compensate for a lack of diplomatic resources, and we discuss implications for participation, signaling, and deliberation in multilateral diplomacy.}{generative AI, diplomacy, United Nations, AI detection, text as data}

\setcounter{page}{1}\onehalfspacing
\section{Introduction}
Diplomacy is a principal institution through which countries manage their interactions in the international system, ranging from cooperation to conflict.\cite{bull1977,sendingpouliotandneumann2015} An important subset of diplomatic interactions takes place in intergovernmental organizations, such as the United Nations (UN),\cite{pouliot2016} where countries deliberate and bargain over shared international rules.\cite{abbottandsnidal1998} In multilateral diplomacy, prepared public statements, delivered to the wider membership, are a standing feature.\cite{baturodasandiandmikhaylov2017,eckhardetal2023} When countries take the podium, they use prepared texts to signal their intentions,\cite{baturodasandiandmikhaylov2017,kentikelenisandvoeten2021} advocate policy positions, and provide information to shape the design of proposals under consideration.\cite{panke2017}

Since the introduction of consumer-level large language models (LLMs) via ChatGPT in late 2022, generative artificial intelligence (AI) has been increasingly used to draft text in science, business, and domestic politics.\cite{kobaketal2025,liangetal2025a,liangetal2025b,suvantoetal2026,gueorguievaetal2026} Whether it is also used to draft diplomatic texts is less well established. There are reasons to expect that diplomatic texts would see little uptake of AI-assisted drafting, as they concern matters of state and oftentimes need to be cleared by capital before delivery.\cite{neumann2007} Conversely, delegations face heavy workloads, often with few staff,\cite{panke2017} which may lead some to view AI-assisted drafting as an attractive solution. Existing evidence does not settle the matter. AI-generated text has been measured in the press releases of UN country teams,\cite{liangetal2025b} and early studies exist for selected sessions of the General Assembly\cite{tianmanglaandcui2026} and for LLM-associated words in UN statements,\cite{mihci2026} but no study has established the prevalence of AI-generated text in diplomatic statements, whether it varies across time and country characteristics, and how it may change diplomatic discourse.

The use of generative AI may affect three aspects of multilateral diplomacy. To begin with, it may increase equity in participation\cite{panke2017} by lowering the cost of preparing statements for small delegations,\cite{noyandzhang2023} or reduce equity if adoption is concentrated among well-resourced actors, as it is in other domains.\cite{bonneyetal2026,liuhuangandwang2025} Next, it may reduce the ability of countries to signal their intentions,\cite{fearon1997,trager2010,galdinandsilbert2025,cuietal2025} thereby affecting the efficiency of bargaining,\cite{fearon1995} including in multilateral settings.\cite{keohane1984} Finally, it may affect the quality of deliberation, as AI-assisted writing has been shown to diminish variation in style\cite{souratietal2026} and content,\cite{padmakumarandhe2024,doshiandhauser2024} which may lead to homogenization and invite drift toward the linguistic and social biases\cite{agarwaletal2025,souratietal2026} and political leanings\cite{buyletal2026,choietal2026} embedded in LLMs.

Here we measure AI-generated text in national statements at the UN between 2022 and 2026, covering the annual General Debate, the Security Council, and the General Assembly plenary and its main committees. We analyze all General Debate statements and a stratified random sample from the other settings, in total more than 11,000 statements (7.5 million words) in all six official UN languages, focusing the main analysis on 7,084 statements in English. For comparison, we also score joint statements, delivered on behalf of country groupings, resolutions adopted by the General Assembly and the Security Council, and reports of the Secretary-General. Documents are scored with two commercial AI detectors, Pangram and GPTZero, which are supervised classifiers trained to distinguish human-written from AI-generated text and have shown high accuracy across different types of text.\cite{jabarianandimas2025} We classify a document as AI-flagged if a detector determines that it contains AI-generated text, in full or in part.

We report three key findings. First, we find that the prevalence of AI-generated text in statements has risen sharply over time. Whereas the detectors flag no statement prior to the release of ChatGPT in 2022, the prevalence in English-language statements had reached 5 to 6 percent by 2024, and between 43 and 53 percent by 2026, with 26 to 29 percent of statements classified as fully AI-generated. Second, prevalence varies with country characteristics and type of text. The highest proportion of AI-flagged statements is found among countries with small missions in New York and low per-capita income. The lowest proportions are found in statements by major powers and in adopted resolutions, which are negotiated among multiple countries. Third, while we find no strong evidence of homogenization in language or content, AI-flagged statements differ in their linguistic features from other statements by the same country, in that they use longer words, more nominalizations, and shorter sentences. Our findings provide systematic evidence on the prevalence of AI-generated text in diplomatic statements, thereby contributing to a basis for assessing how the AI revolution may affect participation, signaling, and deliberation in multilateral diplomacy.

\section{Detecting AI-generated text in UN documents}

We examine the prevalence of AI-generated text at the UN, the world's principal multilateral organization, focusing on its two key political organs, the General Assembly and the Security Council. The General Assembly is the organization's main deliberative body, in which all 193 members are represented with equal votes. Each September, shortly after its annual session opens, heads of state and government and other high-level representatives deliver public statements in the General Debate, and deliberations then continue across six main committees and the plenary, where resolutions, typically non-binding, are negotiated and adopted. The Security Council, with five permanent and ten elected members, holds the primary responsibility for international peace and security, and can adopt binding resolutions.

Our unit of analysis is the statement, a public speech delivered by a country in its national capacity at a formal meeting. We include all General Debate speeches, together with a stratified random sample of 25 percent of the statements in plenary and committees of the General Assembly and the Security Council, drawn within setting and month, from January 2022 to November 2026. The sample comprises 11,409 statements in the six official UN languages (Appendix A). The main analysis uses 7,084 statements in English, by 166 different countries, whereas 4,325 statements in French, Spanish, Arabic, Russian, or Chinese are reported separately (Appendix B). We also create comparison samples of statements by groups of countries (523 statements), resolutions adopted by the General Assembly and the Security Council (394), and reports of the Secretary-General (419), which are drafted by UN civil servants.

Statements are assessed with two commercial AI detectors, Pangram and GPTZero (the latter for English only). Both detectors are described as neural-network classifiers trained on human and AI-generated text\cite{emiandspero2024,glickenhausetal2026,adametal2026} and have been shown to be capable of high detection accuracy in an independent test.\cite{jabarianandimas2025} We score the first 1,200 words of each text, which covers 95 percent of the English-language statements in full, and exclude texts shorter than 150 words. A statement is AI-flagged if a detector classifies it as ``AI'' or ``mixed,'' that is, as not belonging to the ``human'' class. Pangram classifies a text as AI (henceforth ``fully AI-generated'') if at least 80 percent of it is identified as AI-generated, as human if at least 90 percent is identified as human, and otherwise as mixed.\cite{pangram2026} GPTZero assigns each text a probability of being AI, human, or mixed, classifying it based on the most probable class.\cite{gptzero2026} In practice, Pangram flags a statement if more than a tenth of its text is labeled AI-generated or AI-assisted, and GPTZero flags it unless ``human'' is the most probable class.

The two detectors agree on whether a statement is AI-flagged for 94 percent of scored statements across the entire period (kappa 0.75) and 84 percent (kappa 0.68) for 2026, when AI-flagged texts were most prevalent. The false positive rate is assessed by scoring national statements from before the release of ChatGPT, including Security Council statements from 2019 and a broader sample of statements from January to November 2022 (Appendix A). These could not feasibly have been drafted with the assistance of AI. Of these, Pangram flags 0 of 1,496 statements and GPTZero 0 of 1,829 statements, implying an upper 95 percent confidence bound on the false positive rate of at most 0.25 percent.

\section{Prevalence over time}

\begin{figure}[!tb]
\caption{Prevalence of AI-flagged statements at the United Nations}\label{fig:prevalence}
\centering\includegraphics[width=\textwidth]{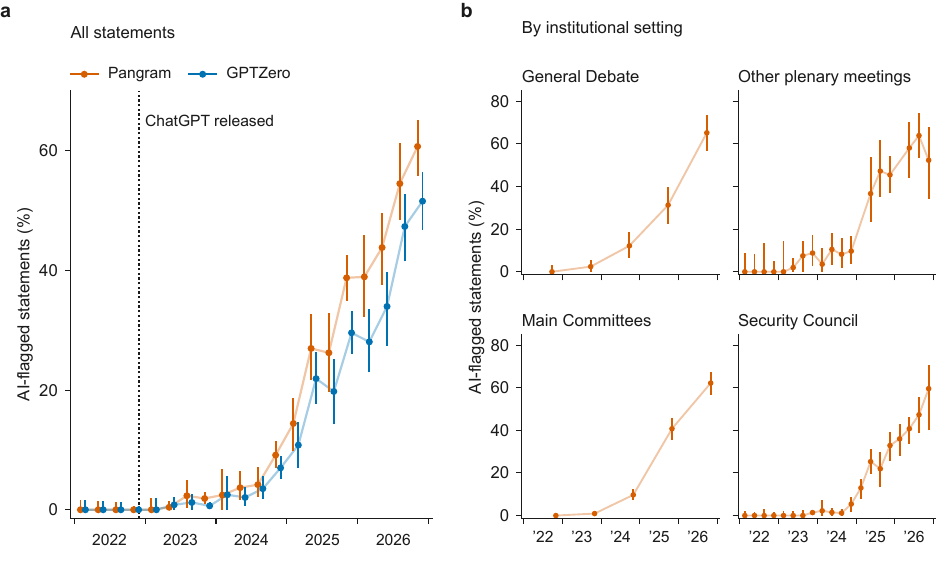}
\fignotes{\textbf{Panel (a)}, share of statements that are AI-flagged, by quarter, 2022--26. A statement is AI-flagged if a detector classifies it as AI-generated in whole (``AI'') or in part (``mixed''). Scores for 7,084 English-language statements. The dotted line marks the release of ChatGPT on 30 November 2022. \textbf{Panel (b)}, share of statements flagged by Pangram in four institutional settings. The General Debate and the main committees of the General Assembly are reported by year, and the General Assembly plenary and the Security Council are reported by quarter. Vertical lines show 95\% confidence intervals.}
\end{figure}

Figure~\ref{fig:prevalence}a shows the increase in AI-flagged statements at the UN over time. In the Pangram series, the yearly proportion of flagged statements rose from 0 percent in 2022 to 1.5 percent in 2023, 6.4 percent in 2024, 31 percent in 2025, and 53 percent in 2026. For GPTZero, the corresponding proportions were 0, 0.7, 4.8, 24, and 43 percent. Of the 2026 statements, Pangram classifies 26 percent as fully AI-generated and 26 percent as mixed, whereas GPTZero classifies 29 percent as fully AI-generated and 14 percent as mixed (Fig.~\ref{fig:A1}). Thus, within four years of the release of ChatGPT, roughly half of English-language statements delivered at the UN are classified as containing AI-generated text.

We observe the same pattern across institutional settings. Figure~\ref{fig:prevalence}b charts the proportion of AI-flagged statements delivered in three different settings of the General Assembly and in the Security Council, tracing rising curves across all four. By 2026, the proportion of flagged statements had increased to 65 percent in the General Debate, 62 percent in the main committees, 58 percent in other plenary meetings, and 44 percent in the Security Council. That AI-flagged statements appeared in UN forums covering different issue areas, from security to administrative and budgetary matters, and of varying political prestige, from the high-level General Debate to routine matters in the main committees, is an indication of the broad uptake of AI in drafting diplomatic statements.

These patterns are robust to year-to-year changes in the composition of speakers and extend beyond English-language statements. If we compare each country with itself over time, including fixed effects for country and setting, the flagged share is 49 percentage points higher in 2026 than in 2022. Across languages, we find that, of statements from 2026 in Spanish, 53 percent are flagged by Pangram, whereas the proportions are 40 percent for French, 11 for Arabic, 3 for Russian, and zero for Chinese (Fig.~\ref{fig:A2}). Since the detector appears to have a higher false negative rate for non-English languages (Appendix A), these proportions may understate AI-assisted drafting.

\begin{figure}[!tb]
\caption{AI-flagged statements by country characteristics}\label{fig:countries}
\centering\includegraphics[width=\textwidth]{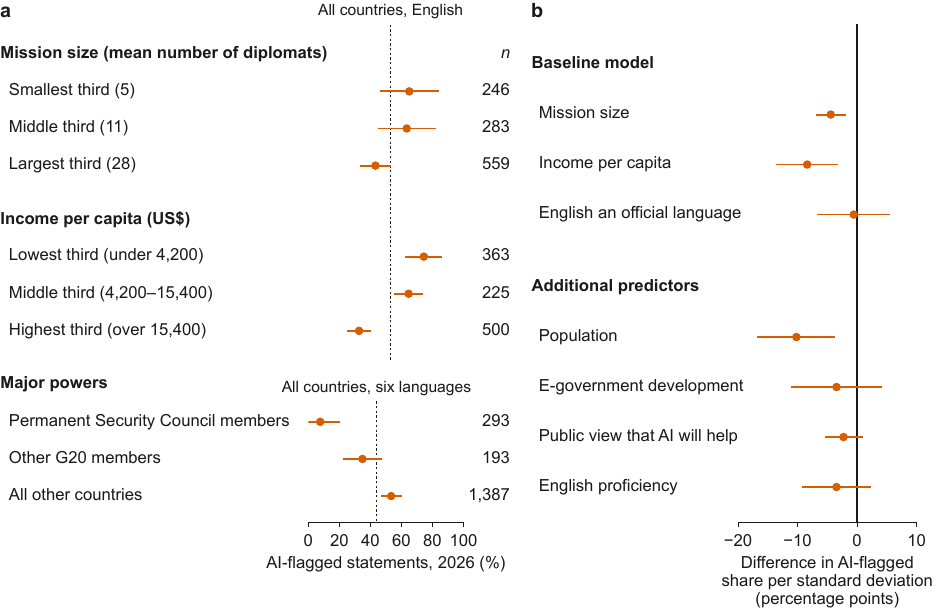}
\fignotes{\textbf{Panel (a)}, proportion of statements flagged by Pangram in 2026, with countries grouped by mission size (number of diplomats), income (GDP per capita), and major-power status. The dotted vertical lines mark the proportion for all countries in the sample used, which is statements in English (\textit{n} = 1,088) for mission size and income per capita, and statements in all six UN languages (\textit{n} = 1,873) for major-power status. \textbf{Panel (b)}, estimates of differences in the proportion of flagged statements, English-language statements, 2024--26 (\textit{n} = 4,026; 3,406 for public view of AI and 2,558 for English proficiency), from linear probability models, controlling for statement word length, and with fixed effects for setting-year and regional group. Continuous predictors standardized across countries, and additional predictors added separately into the baseline model. Whiskers show 95\% confidence intervals from standard errors clustered by country.}
\end{figure}

\section{Variation across countries}

Figure~\ref{fig:countries}a charts the proportion of AI-flagged statements in 2026 by mission size, income, and major-power status. On size, we observe that countries with the largest missions at UN Headquarters, as measured by the number of diplomats listed in the UN's directory of permanent missions,\cite{un20192021} delivered a lower proportion of flagged statements (43 percent) than countries with missions in the smaller and middle categories (65 and 63 percent), a difference that is statistically significant (\textit{P} = 0.012). On income, we observe that the poorest third of countries had the highest prevalence of flagged statements, whereas the richest third had the lowest (42 percentage point difference). This gap stems mainly from fully AI-generated statements, which make up 46 percent of statements by the poorest third and 10 percent by the richest third, whereas the proportions of mixed statements are similar (28 and 22 percent). On major-power status, measured across all six languages, we find that permanent members of the Security Council and other members of the G20 grouping both exhibited lower proportions of AI-flagged statements, at 8 and 35 percent, than other countries, at 53 percent (differences significant at \textit{P} < 0.001 and \textit{P} = 0.006). In English-language statements alone, the corresponding proportions are 18, 38, and 59 percent.

Figure~\ref{fig:countries}b reports estimates from models that include country and mission-level characteristics, controlling for institutional setting, year, region and statement length. We leave major-power status out since it is correlated with mission size and population. We find that the differences for mission size and income per capita hold when estimated jointly. Compared with a country with an average-sized UN mission (10 diplomats), a country with a mission one standard deviation larger (22 diplomats) has a 4 percentage point (\textit{P} < 0.001) lower proportion of flagged statements. For income, a country with per capita income one standard deviation larger than the average (\$32,700 against \$8,200) has a proportion 8 percentage points lower (\textit{P} = 0.002). Countries with English as an official language do not differ from other countries and there are no clear associations with e-government development, public AI attitudes, or English proficiency. Population is negatively associated with flagged statements, but since more populous countries also tend to have larger UN missions, the two cannot be separated.

\begin{figure}[!tb]
\caption{AI-flagged text by type of text and issue area}\label{fig:types}
\centering\includegraphics[width=\textwidth]{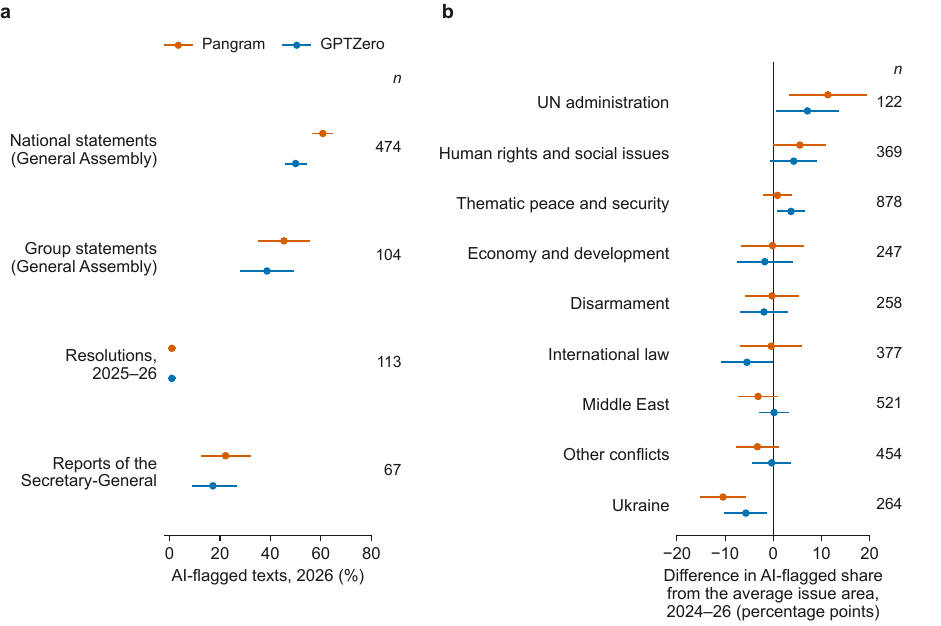}
\fignotes{\textbf{Panel (a)}, proportion of AI-flagged diplomatic texts in 2026 (resolutions, 2025--26). Four sets of texts are shown: national statements in the plenary and main committees of the General Assembly; statements delivered on behalf of groups in the same settings; resolutions adopted by the General Assembly and the Security Council; and reports of the Secretary-General, which are authored by UN civil servants. \textbf{Panel (b)}, difference in the proportion of AI-flagged national statements between each issue area and the average issue area, 2024--26, from linear probability models, controlling for statement length, and including fixed effects for country-year and quarter (\textit{n} = 3,490 English-language statements in the Security Council, the plenary and the main committees, of which 3,420 enter the estimates). Whiskers show 95\% confidence intervals.}
\end{figure}

\section{Variation across types of text and issue areas}

The prevalence of AI-flagged text also depends on the type of diplomatic text (Fig.~\ref{fig:types}a). In 2026, statements made in the General Assembly on behalf of single countries were more likely to be AI-flagged (61 percent) than statements made on behalf of groups of countries (45 percent), which are common in the General Assembly, where coalitions such as the Group of 77 and the Non-Aligned Movement often set the tone for political negotiations.\cite{laatikainenandsmith2017,baumannetal2024} The difference is even more marked for resolutions, which emerge from multilateral bargaining, leaving less space for singular authorship. In 2025--26, only one of 113 resolutions adopted in the Security Council and General Assembly was flagged. For reports of the Secretary-General, which emerge from the UN's bureaucracy, the flagged proportion in 2026 (22 percent) was considerably lower than in national statements, but higher than in previous years (no such reports were flagged in 2022--24; Fig.~\ref{fig:A3}).

Prevalence also varies with the issue under discussion. In Fig.~\ref{fig:types}b, we report AI-flagged text in national statements categorized into nine common issue areas, for the same country and in comparison with the average prevalence. We note that few issue areas deviate significantly from the average, indicating that AI-flagged texts are found in statements addressing a broad set of issues. However, we note that prevalence is highest in statements dealing with UN administration (11 percentage points; \textit{P} = 0.045) and lowest in those addressing Ukraine ($-$10 percentage points; \textit{P} < 0.001). These estimates compare statements by the same country in the same year, implying that the differences are not driven by which countries speak on a given topic.

To identify which parts of statements are most likely to incorporate AI-generated text, we cut statements into ten segments of equal length and measure how much of each segment Pangram attributes to AI. We use the 1,162 English-language national statements flagged by Pangram in 2024--26 and leave out the first and last sentences and all courtesies. In the first tenth, 50 percent of the text is attributed to AI, whereas the proportion is 64 to 69 percent in each of the other nine segments (Fig.~\ref{fig:A4}a). This indicates that AI-assisted drafting is less likely to be used (or remain) in the opening parts of a diplomatic statement, possibly because attention from audiences is highest in that part of delivery, or because delegations focus revision efforts on the initial segments of AI-drafted statements.

\begin{figure}[!tb]
\caption{Linguistic features of AI-flagged statements}\label{fig:language}
\centering\includegraphics[width=\textwidth]{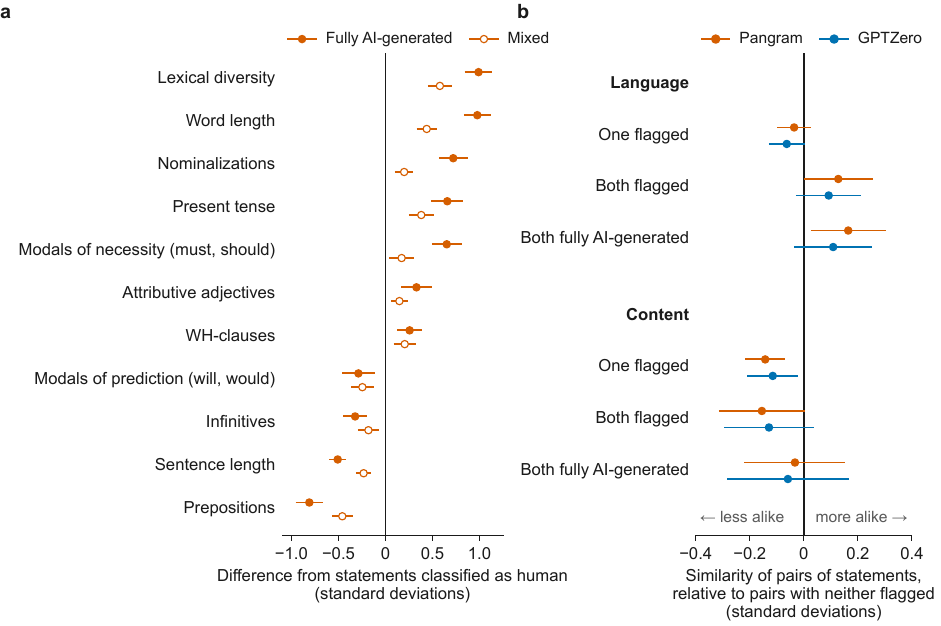}
\fignotes{\textbf{Panel (a)}, difference between statements classified by Pangram as fully AI-generated (\textit{n} = 404) or mixed (\textit{n} = 538) and statements classified as human, with fixed effects for country-year and meeting, 2023--26 (\textit{n} = 4,787 English-language statements in the General Assembly and the Security Council). We display the 11 of 66 linguistic features for which the difference between flagged and unflagged statements is significant with both detectors after Holm correction for multiple testing. \textbf{Panel (b)}, similarity of pairs of statements by different countries at the same meeting (\textit{n} = 21,701 pairs, 2023--26), for pairs with one statement flagged, both flagged or both classified as fully AI-generated, relative to pairs with neither flagged. On language similarity, we use Burrows's Delta. On content, we use cosine similarity of sentence embeddings. Whiskers show 95\% confidence intervals.}
\end{figure}

\section{Linguistic features of AI-flagged statements}

To examine how AI may shape the language used in statements, we compare the linguistic features of AI-flagged statements with those of unflagged statements, within the same country (Fig.~\ref{fig:language}a). We measure 66 linguistic features commonly studied in corpus linguistics.\cite{biber1988,reinhartetal2025} After correcting for multiple comparisons,\cite{holm1979} 11 such features differ significantly between flagged and unflagged statements with both detectors. These differences suggest that, compared with unflagged statements, fully AI-generated statements have greater lexical diversity, shorter sentences, longer words, more nominalizations, and fewer prepositions. For instance, fully AI-generated statements have sentences 3.2 words shorter than unflagged statements (mean sentence length is 25 words). For statements flagged as mixed, we observe the same linguistic profile but less accentuated (hollow circles in Fig.~\ref{fig:language}a). Several of these features, and especially the more frequent nominalizations, correspond to what Reinhart et al.\cite{reinhartetal2025} describe as the ``noun-heavy, informationally dense writing style'' that LLMs typically produce. We further note that, since the release of ChatGPT, countries with higher proportions of AI-flagged statements have moved closer to this linguistic profile than other countries on all 11 features (Fig.~\ref{fig:A4}c).

Comparing 21,701 pairs of statements delivered at the same meeting, we find that AI-flagged statements are somewhat convergent in language but not clearly so in terms of content (Fig.~\ref{fig:language}b). We estimate language similarity using Burrows's Delta,\cite{burrows2002,argamon2008} a measure of stylistic difference, across the 66 linguistic features (Appendix A). There is some evidence of convergence in statements most heavily reliant on AI. Pairs of statements classified by Pangram as fully AI-generated are 0.16 standard deviations more similar than pairs of unflagged statements (\textit{P} = 0.020) but the other comparisons are not statistically significant at the \textit{P} < 0.05 level. We estimate content similarity using cosine similarity of sentence embeddings,\cite{reimersandgurevych2019} a conventional measure in studies of textual homogenization.\cite{doshiandhauser2024,agarwaletal2025} We find that pairs of AI-flagged statements, whether fully AI-generated or mixed, are not more similar to each other than two unflagged statements.

\section{Discussion}

We provide evidence that generative AI is now widely used in diplomatic discourse at the UN. In English-language national statements, the proportion of AI-flagged statements rose from zero percent prior to the release of ChatGPT to between 43 and 53 percent in 2026, with 26 to 29 percent of statements classified as fully AI-generated. The increase is observed across institutional settings, including the General Assembly and the Security Council, across policy issues, and within countries over time. Prevalence is highest among countries with smaller UN missions and low per capita incomes, and lowest among major powers with large missions and in resolutions that are jointly negotiated. AI-flagged statements exhibit a different linguistic profile than other statements and those classified as fully AI-generated are slightly more similar to each other in terms of style but not in terms of content.

These estimates place the prevalence of AI-generated text in diplomatic statements in 2026 above that reported for other forms of political and public communication. Studies of AI-generated text in US newspaper articles,\cite{russelletal2026} US electoral campaigns,\cite{gueorguievaetal2026} and parliamentary texts in the UK and Sweden\cite{suvantoetal2026} have most recently estimated its prevalence at between 8 and 15 percent. Methods and contexts vary across studies so the comparison is indicative, at best, but may suggest that AI adoption in diplomacy, as reflected in UN statements, has been relatively rapid.

The diffusion of generative AI in the preparation of diplomatic statements may have implications for multilateral diplomacy. A first implication concerns participation. Our finding that AI-flagged statements are most prevalent among poorer countries with smaller missions, although the general population of such countries often exhibits low use of such technologies,\cite{liuhuangandwang2025} suggests that AI-assisted drafting may compensate for a lack of diplomatic resources. While multilateral organizations grant countries formally equal rights to speak, the ability to use these rights depends on staff and expertise, which are distributed asymmetrically across diplomatic missions.\cite{panke2017} If it lowers the cost of preparing statements, generative AI may diminish the consequences of such resource differences. Whether such substitution also allows smaller delegations to become more active, and exert greater influence, is an important area for future research, with implications for the inclusiveness and responsiveness---and hence, legitimacy---of multilateral organizations.\cite{tallbergandzurn2019,lundgrenetal2023}

A second implication concerns signaling. Cooperation among countries depends on information about each other's preferences and intentions,\cite{keohane1984} and statements in intergovernmental organizations are an important channel via which governments signal such information to each other.\cite{eckhardetal2023,kentikelenisandvoeten2021,baturodasandiandmikhaylov2017} The prevalence of AI-generated text that we document may contribute to weakening such signaling. For instance, as the cost of producing statements decreases, the fact that a country prepares a statement on an issue, and the length of that statement, may end up carrying less information about its priorities than in a world without AI, where such statements are costlier and hence more informative. A related pattern has been identified for AI-assisted job applications, where diminishing costs of preparing tailored applications have lowered their signaling value to employers.\cite{galdinandsilbert2025,cuietal2025} As we know that audiences place less trust in the authors of texts that they know or assume to be AI-generated,\cite{schilkeandreimann2025,zhuandmolnar2026} we may also expect that diplomatic statements will be received with greater uncertainty about whether their content reflects viewpoints and beliefs genuinely held by the sending government.

A third implication concerns diplomatic language and deliberation. Studies find that AI-assisted writing can reduce variation in content\cite{padmakumarandhe2024,doshiandhauser2024} and style,\cite{souratietal2026} which raises concerns that AI-assisted drafting may narrow the range of arguments that countries bring to multilateral deliberation. We find limited evidence of such homogenization in UN statements. While AI-flagged statements exhibit a different linguistic profile than other statements, and fully AI-generated statements are slightly more similar to each other in terms of style, they are not more similar in terms of content. This suggests that generative AI is so far associated with changes in how countries express themselves (Fig.~\ref{fig:A4}c), in line with evidence that LLMs can lead to a more homogeneous style while leaving content largely unchanged.\cite{souratietal2026} Whether deeper reliance on AI-assisted drafting will come to affect the substance of what countries argue, or, as one experiment suggests, ``homogenize writing toward Western norms, diminishing nuances that differentiate cultural expression,''\cite{agarwaletal2025} is a question for future research.

Our study has five main limitations. First, our analysis is restricted to one organization, the UN. While it is the flagship intergovernmental organization, we do not know whether our findings generalize to other organizations or to diplomacy as a broader institution, although we would expect similar patterns in other settings where delegations with limited resources prepare public statements. Second, we rely on commercial detectors, the inner workings of which are not public. We find it reassuring that neither detector flags any sampled statement delivered prior to the release of ChatGPT. However, AI detectors are less able to detect AI-generated text that has been edited after its first production.\cite{weberwulffetal2023,artemovaetal2025} As a result, our estimates may be conservative when it comes to detecting whether AI was used in drafting, and differences between countries may partially reflect the extent to which statements are revised and polished before delivery. Third, while the detectors can identify whether a document contains AI-generated segments, this does not let us identify at what precise stage in the drafting process AI was used. Fourth, AI detectors may not be able to distinguish between text that is genuinely AI-generated and text that, intentionally or by chance, shares features with AI-generated text; as these technologies diffuse and shape perceptions about the appropriate style of UN statements, this may reduce the detectors' accuracy. Finally, while not a direct threat to the present findings, it is possible, even likely, that AI detection will become more difficult as LLMs become more sophisticated,\cite{sadasivanetal2025} making it harder to track future trends in the prevalence of AI-generated text with the methods used here.

\section*{Data and disclosures}
\paragraph{Data.} The texts analyzed are public records of the UN, available from the website of the General Debate, the UN eStatements portal, and the UN's Official Document System. The analysis code and Supplementary Information with full results will be posted with a later version of this paper.

\paragraph{Funding.} This study was completed during M.L.'s fellowship at Tokyo College, University of Tokyo, funded by Riksbankens Jubileumsfond (Bank of Sweden Tercentenary Foundation). Pangram and GPTZero provided scoring credits.

\paragraph{Competing interests.} The authors received a fixed amount of scoring credits from Pangram and GPTZero, the companies that sell the two detectors evaluated and applied in this study. The research was completely independent: the companies had no role in the design, analysis, or reporting.

\paragraph{Use of AI tools.} Claude (Anthropic, including Fable 5.2, Opus 5.5 and 5.6) was used to write and check analysis code, to produce the AI-generated texts used to test the detectors and a first draft of the appendix, and to proofread the manuscript. M.L. checked all output, and both authors are responsible for the content.

\singlespacing

\clearpage\appendix\small\setstretch{1.2}\section*{Appendix A: Data and methods}
\paragraph{Statements.} The unit of analysis is the national statement, a public speech delivered by a country, in its national capacity, at a formal meeting of the General Debate, the General Assembly plenary, one of the six main committees, or the Security Council. General Debate statements were drawn from the files that delegations submit to the General Debate website, plenary and committee statements from the UN eStatements portal, to which delegations upload their texts, and Security Council statements from the verbatim records, in the language of delivery. We used one source per setting for the entire observation period, to rule out that changes in the data source are taken for changes in the text. We did not score any UN translations. Uploading to the portal is incomplete. For 2022--25, we were able to match between 48 and 67 percent of plenary speeches in the verbatim records to an uploaded file, depending on the year. Weighting statements by the inverse of each country's estimated upload rate changes the proportions of flagged statements in the plenary and the committees by at most one percentage point. Statements delivered on behalf of groups of countries are identified as such by the portal.

\paragraph{Sampling.} The General Debate, in which each country speaks once a year, is covered in full. For the other three institutional settings, we drew a random sample of 25 percent, stratified by month (in the main committees by committee and month). Security Council statements were sampled by meeting, i.e., all statements in a sampled meeting are included. The observation period is January 2022 to November 2026, of which January to 29 November 2022 precedes the release of ChatGPT. As an additional pre-ChatGPT baseline we sampled Security Council statements from 2019. The years 2020 and 2021 were excluded since most meetings followed special formats during the pandemic and we are not certain that they are comparable. Observations are weighted by the inverse of their sampling probability when we report proportions, but not in the regression models. Weighted in this way, the 7,084 statements in English represent some 25,700 statements. For the comparison in Fig.~\ref{fig:types}a, we applied the same sampling fraction to group statements, resolutions of the General Assembly and the Security Council, and reports of the Secretary-General.

\paragraph{Text processing.} We extracted the text of each file and used optical character recognition where no usable text could be extracted (129 of the 7,084 statements). Language was identified from the text. Page numbers, addresses, and similar lines were deleted. Scores are based on the first 1,200 words, which is the full text for 95 percent of the English-language statements and for about half of the resolutions and reports. Texts below 150 words were excluded.

\paragraph{Detectors.} Scores were obtained in December 2026 from Pangram (model 4.1) and GPTZero (model 2026-11-04-base). The variable AI-flagged is coded 1 if the detector assigns a text to its class ``AI'' or ``mixed'' and 0 if it assigns it to ``human''. Pangram splits texts into segments and labels each of them, and the 80 and 90 percent rules given in the main text are applied to the share of characters under each label.\cite{pangram2026} Applying these rules to the segments ourselves, we reproduce the class of all statements. GPTZero returns a probability for each of the three classes and the highest probability determines the class.\cite{gptzero2026} Mixed has a different meaning in the two systems: Pangram uses it for texts of which a part is AI-generated, GPTZero also for human texts polished by AI, which make up two thirds of the statements in this class. We use GPTZero for English only. Statements in the other five official languages were scored with Pangram.

\paragraph{Validation.} We checked for false positives by scoring statements from before the release of ChatGPT. None was flagged by either detector, irrespective of setting, regional group, mission size, or income (Fig.~\ref{fig:A5}). In a pilot on 578 texts from 2019, 2021, and 2022, which also included letters and other documents, GPTZero flagged one text (a letter of 197 words) and Pangram none. To check for false negatives, we selected 60 human-written UN speeches, letters, and reports from 2019 and let a language model (Claude, including Opus 5.5) produce five versions of each, from a complete AI draft to a light polish. Complete drafts were flagged in 73 percent of cases by Pangram and 83 percent by GPTZero. For texts where only the middle third was AI-generated, the corresponding proportions were 45 and 42 percent, and for lightly polished texts 0 and 2 percent. Our estimates of prevalence are thus likely to be conservative. In a test with about 20 AI drafts per language, Pangram was less sensitive in other languages, flagging 55 to 70 percent of drafts in French, Spanish, Arabic, and Russian and 40 percent in Chinese.

\paragraph{Country characteristics.} Mission size is measured as the number of diplomats listed for a country in the UN directory of permanent missions (the Blue Book),\cite{un20192021} averaged across the February 2019, September 2020, and December 2021 editions. Income is GDP per capita in 2022, in current US dollars.\cite{worldbank2026} Both variables predate the first AI-flagged statements and are logged, so that the averages given in the text are geometric means. In Fig.~\ref{fig:countries}a, countries are grouped into thirds on each variable. English an official language is coded 1 for countries where English is listed as an official or national language \cite{mayerandzignago2011} (for three countries, the CIA World Factbook\cite{cia2026}). E-government development is the UN's E-Government Development Index of 2022 (ref.~\citenum{undesa2022}), public view that AI will help the share of respondents in the World Risk Poll 2021 who expect AI to mostly help,\cite{lloydsregisterfoundation2022} and English proficiency the EF English Proficiency Index of 2026 (ref.~\citenum{efeducationfirst2026}). Population, in logs, is from the World Bank.\cite{worldbank2026}

\paragraph{Regression models.} Figure~\ref{fig:countries}b presents linear probability models with AI-flagged (Pangram) as the dependent variable, estimated on English-language statements from 2024--26. The baseline model includes mission size, income, English an official language, and statement length (log of words), along with fixed effects for setting-year and regional group. The models exclude the two observer states, the Holy See and the State of Palestine, and countries without data on mission size or income. Each of the four additional predictors is then entered separately. In Fig.~\ref{fig:A6}, we report models for GPTZero, models with sampling weights, models with meeting fixed effects, and models in which all countries count equally. The coefficients for mission size and income are negative in all of these models, but that for income falls short of statistical significance when countries count equally. The difference by mission size also holds in the Security Council and in the General Debate taken separately, where the texts do not depend on uploads, whereas that by income holds in the Security Council but not in the General Debate (Fig.~\ref{fig:A6}). To assess growth within countries, we regressed AI-flagged on year, with fixed effects for country and setting.

\paragraph{Issue areas.} Statements were assigned to nine issue areas. For the main committees we relied on the committee's mandate, for the Security Council and the plenary on the agenda item. The model in Fig.~\ref{fig:types}b includes statement length and fixed effects for country-year and quarter, and coefficients are expressed relative to the average issue area.

\paragraph{Position in the statement.} Flagged statements were divided into ten segments of equal length, for which we calculated the proportion of text that Pangram labels as AI-generated or AI-assisted. We first removed the opening and closing sentences together with other sentences containing greetings, thanks, or congratulations. GPTZero was not used here since its sentence scores follow the classification of the full text.

\paragraph{Linguistic features.} We used pybiber\cite{brown2025} to extract the 67 lexical and grammatical features of Biber,\cite{biber1988} including, e.g., nominalizations, prepositions, modal verbs, and WH-clauses. Largely the same features were used by Reinhart et al.\cite{reinhartetal2025} to compare human and AI-generated text. Features are measured per 1,000 words, with the exception of mean word length and the type-token ratio. We excluded two features found in less than 5 percent of statements, as well as the type-token ratio, which is sensitive to text length, and instead measured lexical diversity as the moving-average type-token ratio in windows of 100 words.\cite{covingtonandmcfall2010} Together with mean sentence length, this gives 66 features. For each of them, we estimated a model with fixed effects for meeting and country-year and a control for statement length, so that flagged statements are compared with unflagged statements by the same country and with other statements at the same meeting. As detectors respond to wording, the profile in Fig.~\ref{fig:language}a is descriptive of flagged statements and not an effect of AI.

\paragraph{Similarity.} The analysis in Fig.~\ref{fig:language}b is based on all pairs of statements by different countries at the same meeting, excluding the General Debate. We measure language similarity by Burrows's Delta, i.e., the mean absolute difference between two statements across the 66 standardized features,\cite{burrows2002,argamon2008} with reversed sign. Delta was originally defined for frequent words; its use with linguistic features is our adaptation. Content similarity is the cosine similarity of sentence embeddings,\cite{reimersandgurevych2019} obtained with the model all-MiniLM-L6-v2, which is built on MiniLM,\cite{wangetal2020} for passages of about 180 words and averaged by statement. Models include meeting fixed effects and the length of both statements, with estimates given in standard deviations among pairs from 2022.

\paragraph{Inference.} All tests are two-sided. Confidence intervals for proportions over time, by setting, and by type of text were obtained by bootstrapping meetings, or documents for resolutions and reports (4,000 draws). Other standard errors are clustered on countries, or, in the similarity models, on meetings. We applied the Holm correction to \textit{P} values for linguistic features and issue areas.

\clearpage\normalsize\singlespacing\section*{Appendix B: Additional figures}
\setcounter{figure}{0}\renewcommand{\thefigure}{A\arabic{figure}}\renewcommand{\theHfigure}{A\arabic{figure}}
\makeatletter\setlength{\@fptop}{0pt}\makeatother
\begin{figure}[!htbp]
\caption{AI-flagged statements by class and extent of AI-generated text}\label{fig:A1}
\centering\includegraphics[width=\textwidth]{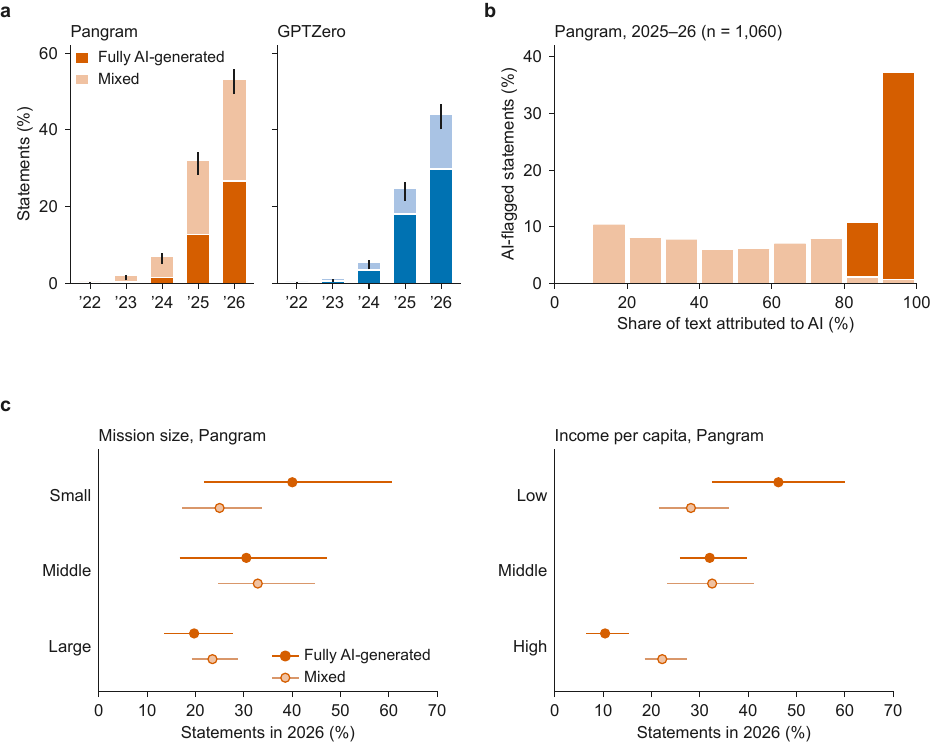}
\fignotes{Both detectors classify a statement as AI, mixed, or human. We refer to statements classified as AI as fully AI-generated, and define a statement as AI-flagged if it is classified as either AI or mixed. Pangram classifies a statement as human if at least 90\% of its text is labeled human, as AI if at least 80\% is labeled AI-generated, and otherwise as mixed. GPTZero assigns the most probable class, where mixed includes human-written text edited by AI as well as statements that combine human-written and AI-generated text. \textbf{Panel (a)}, proportion of English-language statements classified as fully AI-generated (dark) or mixed (light), 2022--26. Vertical lines show 95\% confidence intervals for the proportion of AI-flagged statements, bootstrapped over meetings. \textbf{Panel (b)}, distribution of statements flagged by Pangram in 2025--26 (\textit{n} = 1,060) by the share of their text labeled AI-generated or AI-assisted, with colors as in panel (a). \textbf{Panel (c)}, proportion of statements classified by Pangram as fully AI-generated or mixed in 2026, with countries grouped by mission size and income per capita, as in Fig.~\ref{fig:countries}a. Whiskers show 95\% confidence intervals, bootstrapped over countries.}
\end{figure}
\begin{figure}[!htbp]
\caption{Prevalence of AI-flagged statements by language}\label{fig:A2}
\centering\includegraphics[width=.62\textwidth]{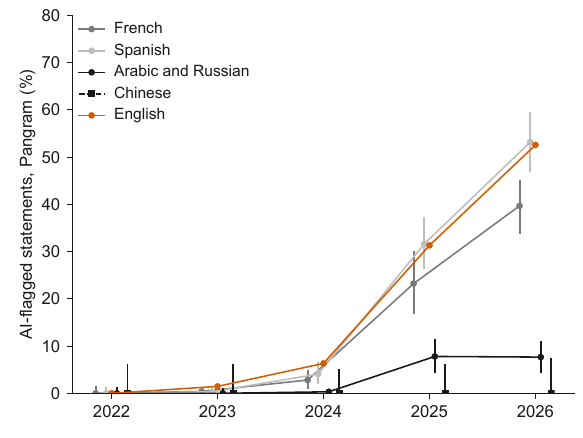}
\fignotes{Proportion of statements flagged by Pangram, by language and year. Statements in Arabic and Russian are pooled. Vertical lines show 95\% confidence intervals, bootstrapped over meetings (not shown for English).}
\end{figure}
\begin{figure}[!htbp]
\caption{Prevalence of AI-flagged text by type of text and year}\label{fig:A3}
\centering\includegraphics[width=\textwidth]{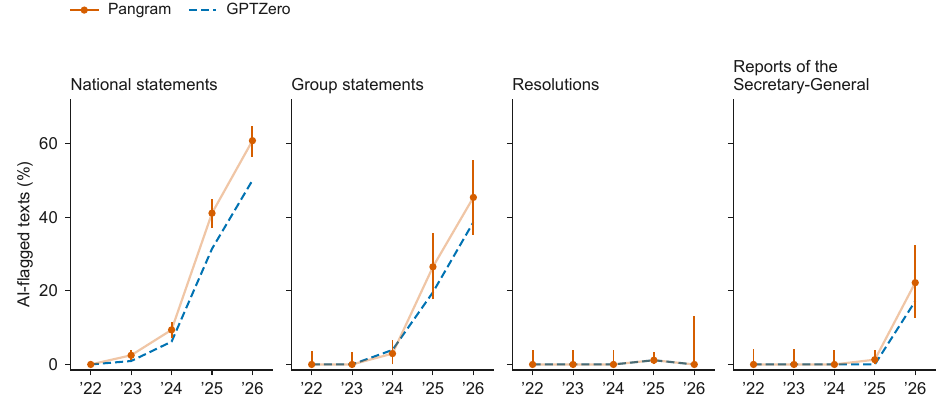}
\fignotes{Proportion of AI-flagged texts by year, for the four sets of texts in Fig.~\ref{fig:types}a: national statements and statements delivered on behalf of groups, both in the plenary and main committees of the General Assembly; resolutions adopted by the General Assembly and the Security Council; and reports of the Secretary-General. English-language texts. Vertical lines show 95\% confidence intervals for Pangram, bootstrapped over meetings (over documents for resolutions and reports).}
\end{figure}
\begin{figure}[!htbp]
\caption{Position of AI-generated text and linguistic features of statements}\label{fig:A4}
\centering\includegraphics[width=\textwidth]{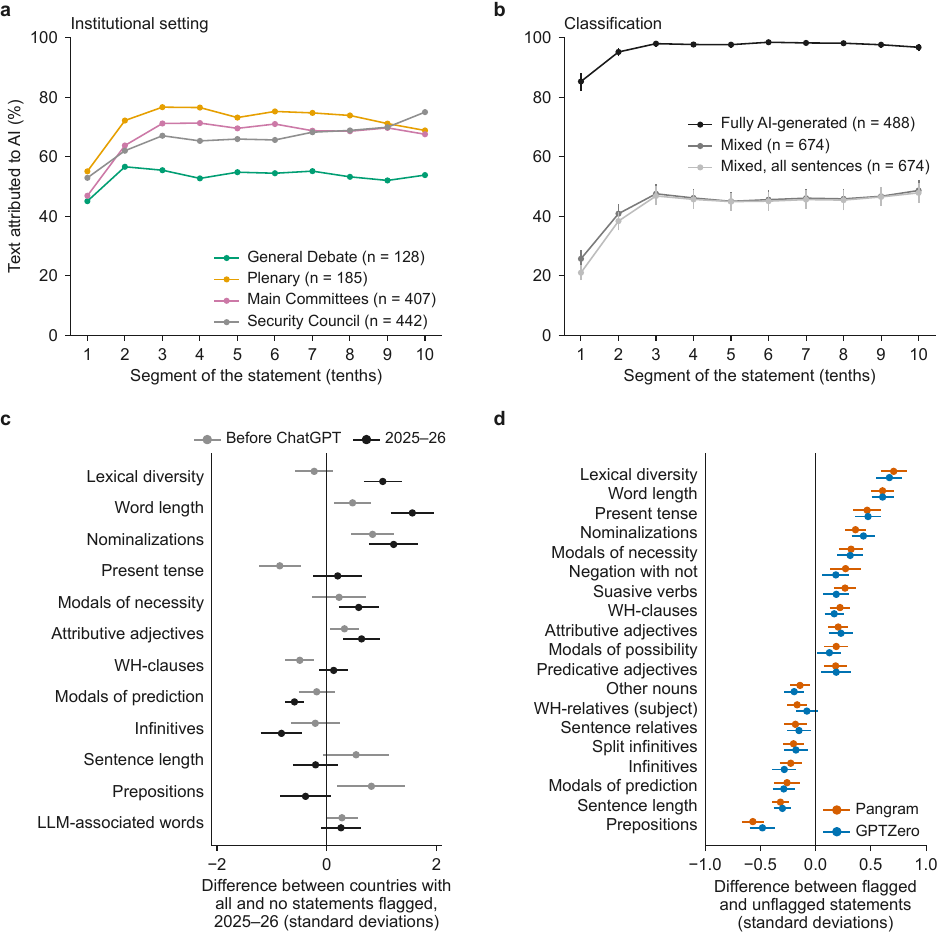}
\fignotes{\textbf{Panel (a)}, mean share of text attributed to AI by Pangram in each of ten segments of equal length, by institutional setting, for AI-flagged statements in 2024--26. Opening and closing sentences and sentences with greetings, thanks, or congratulations are excluded. \textbf{Panel (b)}, the same measure for statements classified as fully AI-generated and as mixed, and for mixed statements with all sentences included. Vertical lines in panel (b) show 95\% confidence intervals, bootstrapped over statements. \textbf{Panel (c)}, association between a country’s proportion of AI-flagged statements in 2025--26 (countries with at least five statements) and the linguistic features of its statements before the release of ChatGPT (gray) and in 2025--26 (black). Estimates show the difference between a country with all statements flagged and a country with none, in standard deviations of statements before the release of ChatGPT, controlling for statement length and with fixed effects for meeting. The style words of Kobak et al.\cite{kobaketal2025} are used to measure LLM-associated words. \textbf{Panel (d)}, difference between flagged and unflagged statements, controlling for statement length and with fixed effects for country-year and meeting, 2023--26. We display the 19 of 66 linguistic features for which the difference is significant with at least one detector after Holm correction for multiple testing. Whiskers in panels (c) and (d) show 95\% confidence intervals from standard errors clustered by country.}
\end{figure}
\begin{figure}[!htbp]
\caption{False positives and detection rates of the two AI detectors}\label{fig:A5}
\centering\includegraphics[width=\textwidth]{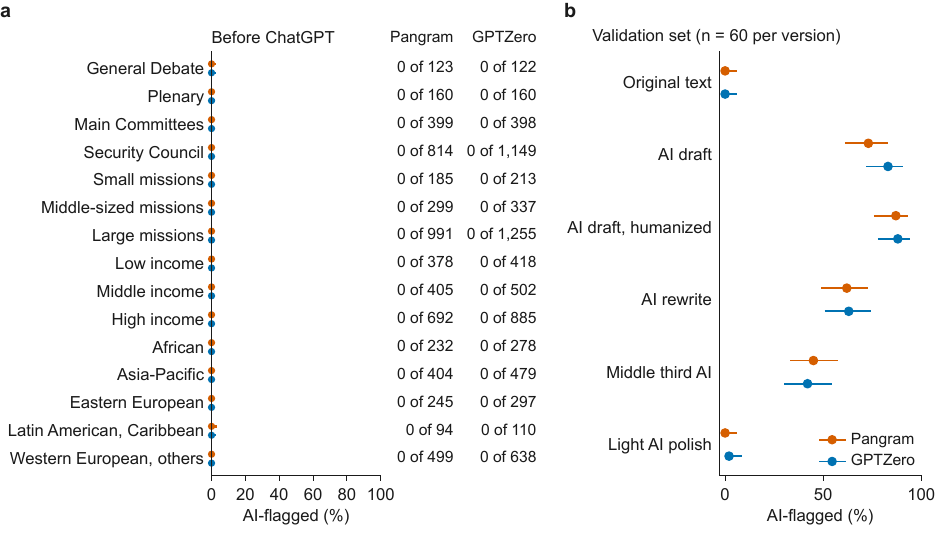}
\fignotes{\textbf{Panel (a)}, proportion of statements flagged among those delivered before the release of ChatGPT (January to November 2022 and, for the Security Council, also 2019), by institutional setting and country characteristics. Columns report the number of statements flagged out of the number scored. As neither detector flags any statement, whiskers show the upper bound of the one-sided 95\% confidence interval. \textbf{Panel (b)}, proportion of texts flagged in a validation set of 60 UN texts from 2019 (speeches, letters, and reports) and five versions of each produced with a large language model (Claude): an AI draft written from a brief, the same draft rewritten to read as if written by a human diplomat (humanized), an AI rewrite of the original text, the original text with its middle third replaced by AI-generated text, and the original text with a light AI polish. Whiskers show 95\% confidence intervals (Wilson).}
\end{figure}
\begin{figure}[!htbp]
\caption{Country characteristics over time and in alternative model specifications}\label{fig:A6}
\centering\includegraphics[width=\textwidth]{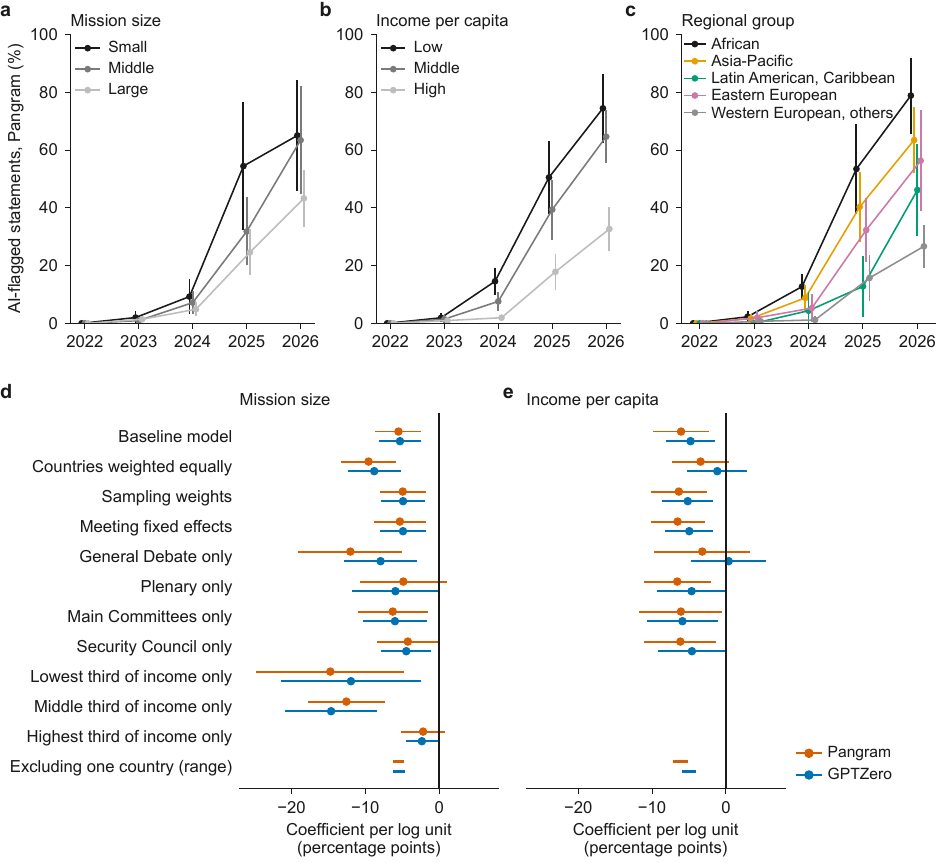}
\fignotes{\textbf{Panels (a) to (c)}, proportion of English-language statements flagged by Pangram, 2022--26, with countries grouped by mission size, income per capita, and UN regional group. \textbf{Panels (d) and (e)}, coefficients for mission size and income per capita, both logged, from linear probability models of AI-flagged statements, 2024--26, in percentage points per log unit. The first row reports the baseline model in Fig.~\ref{fig:countries}b. The following rows weight all countries equally, apply sampling weights, include meeting fixed effects, and restrict the sample to one institutional setting or, for mission size, to countries in one third of income per capita (without income as a predictor). The last row shows the range of coefficients when countries are excluded one at a time. Vertical lines and whiskers show 95\% confidence intervals from standard errors clustered by country.}
\end{figure}
\end{document}